\documentclass[aps,prl,10pt,nofootinbib,twocolumn,floatfix,superscriptaddress]{revtex4-2}
\usepackage[nodisplayskipstretch]{setspace}
\usepackage{xcolor}
\usepackage{amssymb}
\usepackage{amsmath}
\usepackage{mathrsfs}
\usepackage{bm}
\usepackage{etoolbox}
\usepackage[colorlinks=true,linkcolor=blue,citecolor=blue,urlcolor=blue]{hyperref}
\usepackage{graphicx}
\usepackage[english]{babel}
\newcommand{\dd}{\mathrm{d}}
\newcommand{\Gb}{\bar\Gamma}
\newcommand{\Wc}{\mathcal{W}}
\newcommand{\Sc}{\mathcal{S}}
\newcommand{\Rc}{\mathcal{R}}
\newcommand{\Mm}{\mathcal{M}}
\newcommand{\gth}{\mathfrak{g}}
\newcommand{\gb}{\gth_{\rm b}}
\newcommand{\Ig}{\mathcal{I}}
\newcommand{\bK}{\mathbf{K}}
\newcommand{\bE}{\mathbf{E}}
\DeclareMathOperator{\artanh}{artanh}

\makeatletter
\patchcmd{\NAT@citexnum}{--\NAT@penalty}{-\NAT@penalty}{}{}
\makeatother

\begin{document}

\title{\sffamily\bfseries Exact Static Potential at Second Self-Force Order in General Relativity:\texorpdfstring{\\}{ }Elliptic Structure and Gauge Collapse}

\author{Zhengwen Liu}
\affiliation{School of Physics and Shing-Tung Yau Center, Southeast University, Nanjing 210096, China}
\author{Yong Zhang}
\affiliation{Institute of Fundamental Physics and Quantum Technology \& School of Physical Science and Technology,\\
Ningbo University, Ningbo 315211, China}

\begin{abstract}
We derive the static gravitational potential of two masses in general relativity at second order in the mass ratio and to all orders in Newton's constant $G$.
This correction is quadratic in the gauge parameter of a family of harmonic gauges.
When the harmonic condition holds exactly, the linear response to the lighter mass leaves the Schwarzschild rod undeformed and the second-order potential is algebraic.
In the standard harmonic gauge, adjacent multipoles generate a new function expressed as an integral over products of complete elliptic integrals.
The expansion coefficients are rational whenever the gauge parameter is rational.
A separate calculation in the standard harmonic gauge matches the result through $G^{54}$.
\end{abstract}

\maketitle

\noindent{\bf Introduction.}~The attraction between two masses at rest poses one of the simplest nonlinear problems in general relativity, yet its solution to all orders in Newton's constant $G$ remains only partially known.
Because the gravitational field itself gravitates, Newton's potential $-Gm_1m_2/r$ is only the first term of an infinite series in $G$.
The equations of motion derived by Einstein, Infeld and Hoffmann in 1938~\cite{Einstein:1938yz} contain the $G^2$ correction.
Post-Newtonian theory, the systematic expansion for slow motion and weak fields~\cite{Blanchet:2024LRR,SchaferJaranowski:2018}, has since determined the conservative dynamics through fourth post-Newtonian order~\cite{DamourDeruelle:1981CR,DamourJaranowskiSchafer:2001,BlanchetDamourEspositoFarese:2004,DamourJaranowskiSchafer:2014,BernardEtAl:2016}, which includes the static term of order $G^5$.
For arbitrary masses, multiloop calculations extended the static series to $G^8$~\cite{Foffa:2016rgu,DamourJaranowski:2017,Foffa:2019hrb,Blumlein:2019zku,Brunello:2025gpf,Brunello:2026anu} and the stationary energy method to $G^{12}$~\cite{LiuYuan:2026}.

\vskip 4pt
Expanding instead in the mass ratio $q=m_2/m_1$ retains all powers of $G$ at each order.
At fixed $\alpha=Gm_1/(rc^2)$ the static potential $V$ reads
\begin{equation}\label{eq:expansion}
\frac{V}{m_2c^2}=\Phi_0(\alpha)+q\,\Phi_1(\alpha)+q^2\,\Phi_2(\alpha)+\mathcal O(q^3).
\end{equation}
The potential $V$ is gauge dependent because $r$ is a coordinate separation.
In the standard harmonic gauge the Schwarzschild solution~\cite{Schwarzschild:1916uq} gives the probe term $\Phi_0=\sqrt{(1-\alpha)/(1+\alpha)}-1$.
The first self-force correction was obtained in closed form, while the second, $\Phi_2$, was determined through $G^{12}$~\cite{LiuYuan:2026}.
The first-order result, $\Phi_1=\frac12(\alpha\Phi_0')^2[1-4\alpha+\frac43\alpha^2\artanh\alpha]$, was confirmed by a Green function calculation~\cite{Monteiro:2026}.

\vskip 4pt
The static potential is the velocity-independent part of the conservative interaction, and both expansions also apply to binaries in motion.
Second-order self-force calculations~\cite{BarackPound:2019} have yielded binding energies~\cite{PoundEtAl:2020} and gravitational waveforms~\cite{WardellEtAl:2023}.
The complementary post-Minkowskian expansion retains the full velocity dependence at each order in $G$.
Scattering has been computed for arbitrary mass ratios at $G^3$~\cite{BernEtAl:2019PM,CheungSolon:2020PM3,KalinLiuPorto:2020,Damour:2020rad,DiVecchiaEtAl:2021PM3,HerrmannEtAl:2021PM3,BjerrumBohrEtAl:2021PM3} and $G^4$~\cite{BernEtAl:2021PM4,DlapaEtAl:2021PM4,BernEtAl:2022PM,DlapaEtAl:2022PM,DlapaEtAl:2023PM,Dlapa:2023hsl,DamgaardEtAl:2023PM4,JakobsenEtAl:2023PM4,Dlapa:2024cje,BiniDamour:2024PM4}.
Results at $G^5$ include first~\cite{DriesseEtAl:2024PM5,DriesseEtAl:2025PM,DlapaEtAl:2025PM5} and second~\cite{BernEtAl:2025G5,DriesseEtAl:2026PM5,BernEtAl:2026complete} self-force contributions and nonlocal tails~\cite{DlapaEtAl:2025PM5,Dlapa:2026oyq}.

\vskip 4pt
For point masses at rest, the linear response to the lighter mass interacts with itself at second self-force order, and by stationarity its cubic energy is the only new input~\cite{LiuYuan:2026}.
The challenge lies in summing the couplings among infinitely many multipoles.
In the standard harmonic gauge the source correlators $\Gb_{k,3}$ that enter $\Phi_2$ are integers through $G^{10}$, but $\Gb_{9,3}=1770222336/5$ at $G^{11}$~\cite{LiuYuan:2026}.
Do the coefficients of $\Phi_2$ remain rational at every order?

\vskip 4pt
We determine $\Phi_2$ to all orders in $G$.
Varying the weight $1/\lambda$ of the harmonic gauge-fixing term~\cite{LiuYuan:2026}, we find that $\Phi_2$ is quadratic in $\lambda$, with rational expansion coefficients for every rational $\lambda$.
As $\lambda\to0$, the linear response does not deform the Schwarzschild rod in Weyl coordinates, and $\Phi_2$ becomes algebraic.
In the standard harmonic gauge ($\lambda=1$) a single sum over adjacent multipoles generates the elliptic structure of $\Phi_2$ and accounts for the denominator of $\Gb_{9,3}$.

\vskip 6pt
\noindent{\bf Static energy and gauge.}~The static potential follows from the stationary energy of the two masses and their field.
Hereafter we set $c=1$ and write a static metric~\cite{KolSmolkin:2008} as $\dd s^2=e^{2\phi}\dd t^2-e^{-2\phi}\gamma_{ij}\dd x^i\dd x^j$.
For two point masses at fixed coordinate separation $r$, the energy is
\begin{align}\label{eq:E}
E_\lambda={}&\frac{1}{16\pi G}\int\!\dd^3x\,\sqrt\gamma\,\Big[2|\nabla\phi|^2-R[\gamma]+\frac{1}{2\lambda}|\Delta_\gamma\bm x|^2\Big]\nonumber\\
&+\sum_am_ae^{\phi(\bm x_a)},
\end{align}
where the norms and the curvature scalar $R$ are defined by $\gamma$, and $\Delta_\gamma\bm x$, the Laplacian of the coordinates, vanishes in harmonic coordinates.
We regularize the point masses dimensionally. The potential $V$ is the stationary value of $E_\lambda-m_1-m_2$.

\vskip 4pt
The last term in brackets in~\eqref{eq:E} assigns the weight $1/(2\lambda)$ to the squared violation of the harmonic condition. The standard choice is $\lambda=1$.
Held fixed, the masses do not satisfy their equations of motion, and for $\lambda\ne0$ the harmonic condition is violated in proportion to the force between them.
In the limit $\lambda\to0$ (the exact harmonic gauge), the harmonic condition holds exactly and $\Delta_\gamma\bm x/\lambda$ becomes a Lagrange multiplier.

\vskip 4pt
Following~\cite{LiuYuan:2026}, we replace each nonlinear coupling $m_ae^{\phi(\bm x_a)}$ with a linear source $J_a\phi(\bm x_a)$.
The stationary energy is then $-(r/G)\,\Wc(x,y)$ with $x=GJ_1/r$, $y=GJ_2/r$ and \mbox{$\Wc=\sum_{a,b\ge1}\Gb_{a,b}\,x^ay^b/(a!\,b!)$}.
The correlator $\Gb_{a,b}$ sums connected tree diagrams~\cite{Brunello:2026anu} and first contributes to the potential at $G^{a+b-1}$.
Reversing the signs of $\phi$ and both sources preserves the energy, so $\Gb_{a,b}$ vanishes unless $a+b$ is even.
A Legendre transformation restores the masses,
\begin{equation}\label{eq:closed}
\frac GrV=-\Wc+x\Wc_x+y\Wc_y+x+y-\alpha-q\alpha,
\end{equation}
with $x=\alpha e^{-\Wc_x}$ and $y=q\alpha\,e^{-\Wc_y}$.
Expanding in the source of the lighter mass gives
\begin{equation}\label{eq:Wexp}
\Wc=y\artanh x+\frac{y^2}{2}\,\lambda f_2(x)+\frac{y^3}{6}f_3(x;\lambda)+\mathcal O(y^4).
\end{equation}
Restoring the masses in the first two terms yields $\Phi_0$ and $\Phi_1$ as in~\cite{LiuYuan:2026}, with $f_2=4x^2[1-\frac x3\artanh x]/(1-x^2)^2$.
The only new input at second order is $f_3(x;\lambda)=\sum_{k\,\rm odd}c_k(\lambda)\,x^k$ with $c_k(\lambda)=\Gb_{k,3}(\lambda)/k!$.
When the argument $\lambda$ is omitted, $\lambda=1$ is understood.

\vskip 6pt
\noindent{\bf Second-order potential.}~In the standard harmonic gauge $f_3$ contains a single infinite sum,
\begin{equation}\label{eq:Sdef}
\Sc(x)=\sum_{l\ge0}\Big[4-\frac{3}{2l+5}-\frac{6}{2l+3}+\frac{1}{2l+1}\Big]Q_lQ_{l+1},
\end{equation}
with the Legendre functions of the second kind $Q_l=Q_l(1/x)$.
The sum converges for $|x|<1$, and with $t=\artanh x=Q_0$ we find
\begin{align}\label{eq:f3}
f_3={}&\frac{2x}{(1-x^2)^2}+\frac{16x^3}{(1-x^2)^4}\Big(1-\frac{xt}{3}\Big)\big(3+2x^2-2xt\big)\nonumber\\
&+\frac{4x^2(9x-t-3x^2t)}{(1-x^2)^3}+\frac{4x^4}{(1-x^2)^3}\,\Sc(x).
\end{align}
Substituting this into~\eqref{eq:closed}, we obtain the potential
\begin{equation}\label{eq:Phi2}
\boxed{\ \Phi_2(\alpha)=\tfrac16(\alpha\Phi_0')^3\Big[\frac{\Rc(\alpha)}{1-\alpha^2}+4\alpha^3\,\Sc(\alpha)\Big]\ },
\end{equation}
where, with $t=\artanh\alpha$,
\begin{align}\label{eq:R}
\Rc={}&3-27\alpha+109\alpha^2-68\alpha^3-2\alpha^4+\tfrac{16}{3}\alpha^4(2-\alpha)\,t^2\nonumber\\
&-4\alpha\big(1-3\alpha+16\alpha^2-9\alpha^3-\tfrac13\alpha^4\big)t.
\end{align}
The prefactor is proportional to the cube of $\alpha\Phi_0'$, the scaled radial gravitational force on a probe, whereas $\Phi_1$ contains its square.

\vskip 4pt
Each $Q_l(1/x)$ has rational Taylor coefficients and begins at $x^{l+1}$.
Each $c_k$ is therefore a finite sum of rationals, and restoring the masses through~\eqref{eq:closed} preserves rationality.
The sum $\Sc$ first contributes to $\Gb_{7,3}$.
The first terms of the series are
\begin{equation}\label{eq:series}
\Phi_2=-\tfrac12\alpha^3+6\alpha^4-\tfrac{141}{4}\alpha^5+\tfrac{653}{6}\alpha^6+\dots .
\end{equation}
Its first two terms follow from $\Phi_0$ and $\Phi_1$ under exchange of the masses, and through $G^{12}$ it reproduces all known terms~\cite{LiuYuan:2026}.
At the next order we find $\Gb_{11,3}=60838136832$ and, after restoring the masses, the term $-40402390397\,\alpha^{13}/7257600$ in $\Phi_2$.

\begin{figure}[t]
\centering
\raisebox{-\dp\strutbox}{\includegraphics{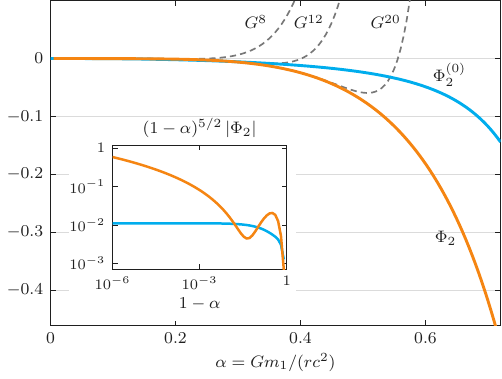}}
\caption{The second-order potential. Solid curves: $\Phi_2$ from~\eqref{eq:Phi2} in the standard harmonic gauge ($\lambda=1$) and the algebraic $\Phi_2^{(0)}$ from~\eqref{eq:Phi2zero} in the exact harmonic gauge ($\lambda=0$). Dashed curves: expansions of $\Phi_2$ through $G^8$, $G^{12}$ and $G^{20}$. Inset: $(1-\alpha)^{5/2}|\Phi_2|$ near the horizon radius $\alpha=1$, where it tends to a constant for $\lambda=0$ and grows as $\ln^2(1-\alpha)$ for $\lambda=1$.}
\label{fig:phi2}
\end{figure}

\vskip 4pt
The expansion in $G$ converges for $|\alpha|<1$, but only slowly at small separations (Figure~\ref{fig:phi2}).
At $\alpha=0.2$, which corresponds to the innermost stable circular orbit of a test body in harmonic coordinates, the expansion through $G^8$ deviates from $\Phi_2$ by $34\%$ and that through $G^{12}$ by $0.3\%$.
At $\alpha=0.3$ the latter has an error of $10\%$, and beyond $\alpha\simeq0.40$ it even becomes positive, whereas $\Phi_2$ is negative throughout $0<\alpha<1$, as shown in~\cite{Companion}.

\vskip 6pt
\noindent{\bf Exact harmonic gauge: Newtonian rods.}~For general $\lambda$ we find that $f_3$ is a quadratic polynomial in $\lambda$,
\begin{equation}\label{eq:lambda}
f_3(x;\lambda)=\frac{2x}{(1-x^2)^2}+\lambda\,f_3^{(1)}(x)+\lambda^2f_3^{(2)}(x),
\end{equation}
where $f_3^{(1)}$ and $f_3^{(2)}$, given in the Supplemental Material, each contain a Legendre sum analogous to $\Sc$, again with rational weights.
The coefficients are therefore rational for every rational $\lambda$.
For example, $\Gb_{3,3}(\lambda)=24+480\lambda^2$ and $\Gb_{5,3}(\lambda)=720+320\lambda+30720\lambda^2$.
In the exact harmonic gauge only the first term remains.
The correlators are then integers, $\Gb_{k,3}(0)=(k+1)!$ for odd $k$, and the second-order potential is algebraic,
\begin{equation}\label{eq:Phi2zero}
\Phi_2^{(0)}(\alpha)=\frac16(\alpha\Phi_0')^3\,\frac{3-3\alpha+\alpha^2+2\alpha^4}{1-\alpha^2}.
\end{equation}
The logarithm in $\Phi_1$ also disappears, and $\Phi_1$ becomes $\Phi_1^{(0)}=\frac12(\alpha\Phi_0')^2$.
We call this simplification gauge collapse.

\vskip 4pt
Through this order the stationary energy $-(r/G)\,\Wc$ in the exact harmonic gauge is that of two Newtonian rods.
Weyl's form of static axisymmetric vacuum fields~\cite{Weyl:1917} represents the Schwarzschild solution as the Newtonian potential of a uniform rod.
Two uniform rods of line density $1/(2G)$ on a common axis in flat space, with half-lengths $x$ and $y$ in units of their center separation, have interaction energy in units of $-r/G$ given by
\begin{equation}\label{eq:rods}
\Big\langle\frac{xy}{1-xs-ys'}\Big\rangle=y\artanh x+\frac{xy^3}{3(1-x^2)^2}+\mathcal O(y^5),
\end{equation}
with $s$ and $s'$ averaged over $[-1,1]$.
This matches~\eqref{eq:Wexp} at $\lambda=0$ through $y^3$.
The cubic term comes entirely from the lighter rod's second moment in the heavier rod's potential.
Although the term in $y^2$ vanishes, the nonlinear coupling that restores the masses still generates $\Phi_1^{(0)}$.
In the exact solution of Bach and Weyl~\cite{BachWeyl:1922} two such rods are held apart by a strut.
Here the Lagrange multiplier cancels the conical singularity between the bodies at first order in $J_2$.

\vskip 4pt
A change in $\lambda$ can be absorbed order by order in $G$ into a worldline redefinition, which also modifies the acceleration- and velocity-dependent interactions~\cite{DamourSchafer:1991,LiuYuan:2026}.

\vskip 6pt
\noindent{\bf Derivation.}~We work in dimensional regularization, order by order in $G$.
An exact result is possible because the space between the bodies contributes at most elementary terms, while the remaining contributions are localized at the bodies, where exact field expansions are available.
A companion paper gives the full derivation~\cite{Companion}.

\vskip 4pt
\emph{Dependence on $\lambda$.} Since the energy is stationary, its derivative with respect to $\lambda$ comes solely from the gauge-fixing term, $\partial_\lambda E_\lambda=-(32\pi G\lambda^2)^{-1}\int\!\dd^3x\sqrt\gamma\,|\Delta_\gamma\bm x|^2$.
Because only the gauge-fixing term and the fixed positions of the bodies break the invariance under coordinate transformations, the sole source of $\Delta_\gamma\bm x/\lambda$ is the force between the bodies.
At cubic order in $J_2$ this derivative involves the first-order metric perturbation and $\Delta_\gamma\bm x/\lambda$ through second order. The Ward identity for coordinate transformations ensures that the derivative is at most linear in $\lambda$, so the cubic energy is quadratic in $\lambda$.

\vskip 4pt
\emph{Reduction to the plane.} In the exact harmonic gauge, the coordinate along the axis is harmonic. Together with its conjugate, it provides coordinates on the plane containing the axis in any number $d$ of spatial dimensions.
At $d=3$ the field equations take Weyl's form, and $\phi$ obeys Laplace's equation in an auxiliary flat space.

\vskip 4pt
\emph{The rod is not deformed.} To first order in the lighter source, this flat space remains unchanged and only the Newtonian potential of a point is added to $\phi$, leaving the heavier rod undeformed.
We establish this result using the tidal fields and a conserved bilinear current in the limit $d\to3$.
The result is consistent with the vanishing static Love numbers of four-dimensional Schwarzschild black holes~\cite{BinningtonPoisson:2009,DamourNagar:2009,KolSmolkin:2012,HuiEtAl:2021}.

\vskip 4pt
\emph{Contributions of the bodies.} In the exact harmonic gauge each cubic field interaction contains a factor $d-3$ or a change of the auxiliary flat space.
The space between the bodies therefore does not contribute, but at the bodies the singular field offsets the vanishing factor.
An exact local solution at the lighter body yields, at every order, a term proportional to the second derivative of the potential of the heavier one, as for a short Newtonian rod.
This is the first term in~\eqref{eq:lambda}.
At the heavier body, a Ward identity for the field energy density leaves only cancelling fluxes and terms with vanishing residues.
The functions $f_3^{(1)}$ and $f_3^{(2)}$ arise from elementary terms and local contributions at the heavier body. Among the products of Legendre functions, only adjacent pairs $Q_lQ_{l+1}$ survive.

\vskip 6pt
\noindent{\bf Elliptic structure and horizon limit.}~The elliptic integrals in the standard harmonic gauge arise from the coupling of adjacent multipoles of the linear response.
Recurrence relations for $Q_l$ reduce the sum $\Sc$ to elementary functions and polylogarithms, together with a single new function and its first two derivatives.
This function, $\Mm=\sum_l\frac{2(l+1)}{(2l+1)(2l+3)}Q_lQ_{l+1}-\artanh x$, has the hypergeometric form
\begin{equation}\label{eq:Z}
\Mm=-\frac{x}{1-x^2}\;{}_4F_3\Big(1,1,1,1;\tfrac12,\tfrac32,\tfrac32;-\frac{x^2}{1-x^2}\Big),
\end{equation}
and obeys a third-order linear differential equation (Supplemental Material).
The homogeneous solutions are quadratic in the complete elliptic integrals $\bK(w)$ and $\bE(w)$ of modulus $w=(1-\sqrt{1-x^2})/x$ and in their counterparts at the complementary modulus $\sqrt{1-w^2}$; $\Mm$ itself is an integral over these solutions.
Products of two elliptic integrals also occur at order $G^4$ in the conservative scattering of two masses~\cite{BernEtAl:2021PM4,DlapaEtAl:2021PM4,BernEtAl:2022PM,DlapaEtAl:2022PM}.

\vskip 4pt
The denominators of the coefficients $c_k$ follow the same pattern for every prime $p\ge5$.
For $k<2p$ they contain at most $p^3$, $p$ does not occur before $k=p+2$, and
\begin{equation}\label{eq:digits}
p\,c_{p+2}\equiv-68,\qquad p^2c_{p+4}\equiv56\pmod p.
\end{equation}
For $p=5$ the second congruence leaves one factor of $5$ in the denominator of $\Gb_{9,3}=9!\,c_9$.
The terms in $1/p^3$ are generated by products of two elliptic integrals (Supplemental Material).
This suggests that polylogarithms of algebraic arguments do not suffice for $f_3$.

\vskip 4pt
Near the Schwarzschild horizon, $\alpha\to1$, the probe energy including its rest mass, $m_2(1+\Phi_0)$, vanishes as $(1-\alpha)^{1/2}$.
The ratios of successive terms in $1+\Phi_0+q\Phi_1+q^2\Phi_2$ grow in magnitude as $q(1-\alpha)^{-3/2}$ in the exact harmonic gauge.
At fixed nonzero $\lambda$ each ratio acquires an additional logarithm (Figure~\ref{fig:phi2}, inset).
The expansion thus becomes nonuniform at $1-\alpha\sim q^{2/3}$ up to logarithmic corrections.

\begin{figure}[!t]
\centering
\raisebox{-\dp\strutbox}{\includegraphics{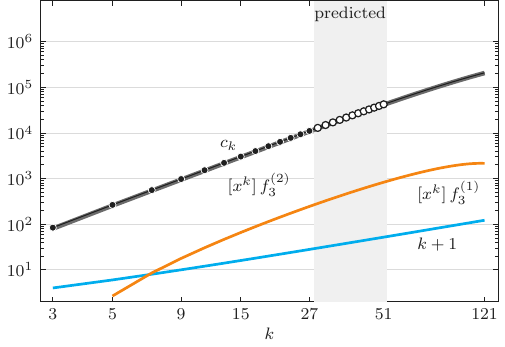}}
\caption{Coefficients $c_k=\Gb_{k,3}/k!$ and their three parts in~\eqref{eq:lambda} at $\lambda=1$. The lines depict the formula through $k=121$, with $[x^k]$ denoting a series coefficient. The curves for $c_k$ and $[x^k]f_3^{(2)}$ nearly coincide. Circles denote the separate calculation. Filled circles indicate coefficients known when the predictions were recorded. Open circles in the shaded band denote values subsequently reconstructed from residues modulo five primes (Supplemental Material).}
\label{fig:tests}
\end{figure}

\vskip 6pt
\noindent{\bf Predictions and verification.}~A separate multipole calculation of $c_k$ employs exact arithmetic modulo large primes. It relies on inferred summation relations and a local correction from a second calculation (Supplemental Material). The derivation above requires neither.
When we first assembled the formula, the separate calculation had reached $k=27$.
At that stage $f_3^{(2)}$ had been derived, the first term in~\eqref{eq:lambda} was conjectural, and $f_3^{(1)}$ had been fitted to the coefficients through $k=27$.
We recorded the predictions for all odd $k\le121$ before extending the calculation.
For the twelve new coefficients, $k=29,31,\dots,51$, all 60 residues modulo five large primes match the predictions (Figure~\ref{fig:tests}).
Since only odd powers appear in $f_3$, the next new coefficient first contributes at $G^{55}$.
The agreement therefore tests $\Phi_2$ in the standard harmonic gauge through $G^{54}$.
The subsequent derivations of the first term and of $f_3^{(1)}$ reproduce the recorded formula.

\vskip 4pt
We also verified the terms in~\eqref{eq:lambda} separately.
At $\lambda=0$ the separate calculation gives, modulo two large primes, $c_k(0)=k+1$ for every odd $k\le27$, as required by the first term.
Momentum-space integrals provide independent checks of the first two derivatives of $\Gb_{3,3}$ and $\Gb_{5,3}$ with respect to $\lambda$ at $\lambda=1$.
At $\lambda=1$ the correlator $\Gb_{3,3}=504$ agrees with~\cite{Foffa:2016rgu,DamourJaranowski:2017}, $\Gb_{5,3}=31760$ with~\cite{Brunello:2025gpf,Brunello:2026anu}, and $\Gb_{7,3}$ and $\Gb_{9,3}$ with~\cite{LiuYuan:2026}.

\vskip 6pt
\noindent{\bf Conclusions and discussion.}~The first two self-force corrections illustrate how the choice of harmonic gauge affects the analytic structure of the static interaction.
The first correction is linear in $\lambda$ and the second is quadratic.
In the standard harmonic gauge $\Phi_1$ consists of algebraic terms and a single logarithm~\cite{LiuYuan:2026}, whereas at second order the coupling of adjacent multipoles leads to an integral over products of elliptic integrals.
Both become algebraic when the harmonic condition holds exactly.
In this limit the lighter source contributes its point potential in Weyl's flat space without deforming the heavier rod.

\vskip 4pt
Equation~\eqref{eq:Phi2} gives the coefficient of $m_1^km_2^3$ at every order in $G$, providing a benchmark for future multiloop calculations.
Whether the elliptic structure survives in observables will depend on the velocity-dependent interaction.

\vskip 4pt
The next order in the mass ratio requires the field to second order in the lighter mass.
Whether the energy still admits a rod description at that order and whether all coefficients of the static potential are rational remain open questions.
The exact harmonic gauge, where the first-order response is that of a point in flat space, is a natural starting point.

\vskip 6pt
\noindent{\bf Acknowledgments.}~ZL thanks Xing-Bo Yuan for a productive collaboration on this subject.
This work was supported in part by the Start-up Research Fund of Southeast University (No.\,RF1028624160).
YZ is supported by the National Natural Science Foundation of China under Grant No.\,12405086 and by the Ningbo Science \& Technology Bureau under program grant No.\,2024DJRC010009.
Large language models were used under the authors' direction to assist in developing the proofs and editing the manuscript.
The authors take full responsibility for the results and the final manuscript.

\AddToHook{env/thebibliography/begin}{\interlinepenalty=0\clubpenalty=0\widowpenalty=0\brokenpenalty=0\relax}
\makeatletter
\auto@bib@empty
\begingroup
\let\auto@bib@innerbib\@empty

\providecommand{\href}[2]{#2}\begingroup\raggedright\endgroup

\endgroup
\makeatother

\clearpage
\onecolumngrid
\setlength{\parskip}{3pt}
\setcounter{equation}{0}
\setcounter{table}{0}
\renewcommand{\theequation}{S\arabic{equation}}
\renewcommand{\theHequation}{S\arabic{equation}}
\renewcommand{\thetable}{S\arabic{table}}
\renewcommand{\theHtable}{S\arabic{table}}
\begin{center}
{\large\bfseries Supplemental Material}
\end{center}
\vskip 4pt

\noindent This Supplemental Material presents the functions $f_3^{(1)}$ and $f_3^{(2)}$ in~\eqref{eq:lambda}, outlines how they and the potential follow from the energy~\eqref{eq:E}, describes the analytic properties of the result, and summarizes the tests.
The full derivation uses no values of the correlators $\Gb_{k,3}$ and is presented in~\cite{Companion}.

\section*{\texorpdfstring{S1. The functions $f_3^{(1)}$, $f_3^{(2)}$ and the potential}{S1. The functions f3(1), f3(2) and the potential}}

The coefficients of $\lambda$ and $\lambda^2$ in~\eqref{eq:lambda} are, with $t=\artanh x$,
\begin{align}\label{sm:c1c2}
f_3^{(1)}&=\frac{4x^2}{(1-x^2)^2}\Big(\frac x{1-x^2}-t\Big)+\frac{12x^4}{(1-x^2)^3}\sum_{l\ge0}\omega_1(l)\,Q_lQ_{l+1},\nonumber\\
f_3^{(2)}&=\frac{16x^3}{(1-x^2)^4}\Big(1-\frac{xt}{3}\Big)\big(3+2x^2-2xt\big)+\frac{16x^3(2-xt)}{(1-x^2)^3}+\frac{24x^4}{(1-x^2)^3}\sum_{l\ge0}\omega_2(l)\,Q_lQ_{l+1},
\end{align}
with the weights
\begin{align}\label{sm:rho}
\omega_1(l)&=-\frac{45/32}{2l+5}-\frac{32/15}{2l+4}+\frac{57/32}{2l+3}+\frac{23/96}{2l+1}+\frac{3/160}{2l-1},\nonumber\\
\omega_2(l)&=\frac23+\frac{13/64}{2l+5}+\frac{16/15}{2l+4}-\frac{121/64}{2l+3}+\frac{3/64}{2l+1}-\frac{3/320}{2l-1}.
\end{align}
The combination $24\omega_2+12\omega_1$ equals four times the bracket in~\eqref{eq:Sdef}; at $\lambda=1$, the three terms in~\eqref{eq:lambda} sum to~\eqref{eq:f3}.

Solving~\eqref{eq:closed} in powers of $q$, with $A=\artanh\alpha$ and all functions evaluated at $\alpha$, gives $\Phi_1=\frac12\alpha(1+\Phi_0)^2(\alpha A'^2-\lambda f_2)$ and
\begin{equation}\label{sm:Phi2gen}
\Phi_2=\frac{\alpha^2(1+\Phi_0)^3}{6}\Big\{3\alpha^2A'^4-\alpha A'^3-3\alpha^2A'^2A''-6\lambda\alpha A'^2f_2+3\lambda\alpha A'f_2'+3\lambda^2f_2^2-f_3(\alpha;\lambda)\Big\}.
\end{equation}
This reduces to~\eqref{eq:Phi2} with~\eqref{eq:R} at $\lambda=1$ and to~\eqref{eq:Phi2zero} at $\lambda=0$.

\section*{S2. Dependence on the gauge parameter}

The violation of the harmonic condition, measured by the vector $\Theta^i=-\Delta_\gamma x^i$, is sourced solely by the forces that hold the bodies fixed.
Only the gauge-fixing term in~\eqref{eq:E} and the fixed positions of the bodies break the invariance under coordinate transformations. The invariance of all other terms implies a Ward identity for $\Lambda_i=\Theta_i/\lambda$, written with $\gth^{ij}=\sqrt\gamma\gamma^{ij}$,
\begin{equation}\label{sm:Ward}
\partial_i\big(\gth^{im}\partial_m\Lambda_j\big)-\lambda\,\partial_i\big(\gth^{im}\Lambda_m\Lambda_j\big)=-16\pi G\sum_aF_{aj}\,\delta(\bm x-\bm x_a),
\end{equation}
where $\bm F_a=\partial W/\partial\bm x_a$, with $W=-(r/G)\Wc$ the stationary energy, is the force holding body~$a$ fixed.
Because the energy is stationary, only the explicit dependence on $\lambda$ contributes to its derivative. With body~1, the heavier one, at the origin and body~2 at a distance $r$ on the $z$ axis, $\Lambda_i$ is directed along the axis, $\Lambda_i=\Lambda\delta_{iz}$, and
\begin{equation}\label{sm:envelope}
\partial_\lambda W=-\frac1{32\pi G}\int\dd^3x\,\gth^{zz}\Lambda^2.
\end{equation}

Write $X_{(j)}=[J_2^j]X$ and use the subscript $\mathrm b$ for the background of body~1.
At first order, $\Lambda_{(1)}$ is independent of $\lambda$; the metric is related to that at $\lambda=0$ by a coordinate shift proportional to $\lambda F$, where $F$ is the first-order holding force.
The second-order force is at most linear in $\lambda$ by~\eqref{eq:Wexp}. The other sources in~\eqref{sm:Ward} involve the first-order metric or the explicit factor of $\lambda$, so $\Lambda_{(2)}$ is also at most linear in $\lambda$. Accordingly, the cubic term in~\eqref{sm:envelope} has integrand
\[
[J_2^3]\big(\gth^{zz}\Lambda^2\big)=\gth^{zz}_{(1)}\Lambda_{(1)}^2+2\gb^{zz}\Lambda_{(1)}\Lambda_{(2)},
\]
which is at most linear in $\lambda$. Integration then yields the quadratic polynomial~\eqref{eq:lambda}.
Extracting the powers of $J_2$ and setting $G=r=J_2=1$, so that $GJ_1=x$ and $F=x/(1-x^2)$, we obtain
\begin{equation}\label{sm:c1c2int}
\begin{gathered}
f_3^{(1)}=\frac{48\pi x^2}{(1-x^2)^2}\,\delta\Ig_0,\qquad f_3^{(2)}=\frac{16x^3}{(1-x^2)^4}\Big(1-\frac{xt}{3}\Big)\big(3+2x^2-2xt\big)-\frac{96x^3}{(1-x^2)^3}\,Y,\\
\Ig=\int\!\dd^3x\,\gb^{zz}u^2,\qquad Y=\pi\!\int\!\dd^3x\,\gb^{iz}\partial_i\zeta\,u^2,
\end{gathered}
\end{equation}
where $D_{\rm b}=\partial_i(\gb^{ij}\partial_j)$, $D_{\rm b}u=\delta_1-\delta_2$ and $\delta_a=\delta(\bm x-\bm x_a)$. The axial component of the coordinate shift is $\lambda F\zeta$, with $D_{\rm b}\zeta=16\pi\,\gb^{zz}u$ and $\zeta(\bm x_1)=0$. The variation $\delta\Ig_0$ induced by body~2 at $\lambda=0$ includes changes in both the metric and the Green functions appearing in $u$~\cite{Companion}.

\section*{S3. The exact harmonic gauge}

\emph{Reduction to the plane.} The coordinate $Z$ along the axis is a harmonic function at $\lambda=0$, and we use it and its conjugate function $T$ as coordinates on the plane that contains the axis. The metric in $d=n+2$ dimensions is then specified by one function $U$ and a conformal factor $\varsigma$, and the energy of the field is
\begin{equation}\label{sm:E0}
\frac{\Omega_n}{16\pi G}\int\!\dd T\dd Z\Big\{\frac{n+1}n\big(\phi_Z^2+U\phi_T^2\big)+\frac\varsigma2\big(U_{TT}+(\ln U)_{ZZ}\big)-n(n-1)e^{\varsigma}U^{\frac{n-2}{2n}}-\frac{2n-1}{4n}\frac{U_T^2}{U}+\frac1{4n}\big((\ln U)_Z\big)^2\Big\},
\end{equation}
where subscripts denote derivatives and $\Omega_n$ is the area of the unit $n$-sphere.
At $d=3$ Weyl's form $U=2T$ solves the equation for $U$, and $\phi$ obeys Laplace's equation in a flat space with cylindrical radius $\sqrt{2T}$, in which the field of body~1 is the potential of a uniform rod of half-length $GJ_1$.

\emph{The rod is not deformed.} At first order in $J_2$, holding $(T,Z)$ fixed away from the bodies, we find as $d\to3$
\begin{equation}\label{sm:rodstatement}
\delta U=\mathcal O(d-3),\qquad\delta\phi\to-\frac{1}{r_2},
\end{equation}
where $r_2$ is the distance from body~2 in Weyl's flat space.
The source expansion at generic $d$ excludes a free mode that decays away from body~1. The tidal solutions and a conserved bilinear current rule out induced multipoles from near-degenerate modes as $d\to3$. Order by order in $G$, the difference between $Z$ and Weyl's axial coordinate is then harmonic everywhere and grows sublinearly at infinity, so it is constant. Its value at body~1 fixes it to zero~\cite{Companion}.

\emph{Contributions of the bodies.} At third order in $J_2$ every term in~\eqref{sm:E0} contains $\delta U$ or a factor $d-3$, so the space between the bodies makes no contribution at $d=3$.
The singular field at the bodies, however, produces a pole $1/(d-3)$ that offsets the small factor.
An exact solution of the field equations near body~2 gives the energy contribution
\begin{equation}\label{sm:Res2}
\frac16\,\partial_z^2\phi_{\rm b}(\bm x_2)=-\frac{x}{3(1-x^2)^2},
\end{equation}
the leading effect of the finite length of one rod in the potential of the other.
The cubic energy in this gauge is $-f_3(x;0)/6$, so this contribution yields the first term in~\eqref{eq:lambda}.
At body~1 we use the covariance of the field energy density away from the sources, omitting the multiplier term and leaving the coordinates on the plane unfixed. Summing the radial powers cancels the fluxes generated by coordinate changes in the response. The remaining terms produce no logarithmic radial integral and hence no local residue~\cite{Companion}.

\section*{\texorpdfstring{S4. The integrals for $f_3^{(1)}$ and $f_3^{(2)}$}{S4. The integrals for f3(1) and f3(2)}}

The local terms bilinear in the multipoles of body~2 involve products of $Q_l$. The expansion about body~1 is
\begin{equation}\label{sm:Heine}
\frac1{r_2}=\frac1x\sum_{l\ge0}(2l+1)\,Q_l(1/x)\,P_l(\sigma)\,P_l(\eta),
\end{equation}
for $\sigma<1/x$, with $\sigma$ the harmonic radius about body~1 in units of $GJ_1$ and $\eta$ the cosine of the angle to the axis.
For $Y$, we match the elementary integral outside the rod to the local expansion at body~1 and subtract the overlap. Only the local term at body~1 contributes to $\delta\Ig_0$, since $\delta U$ vanishes off the bodies at $d=3$. This gives
\begin{equation}\label{sm:targets}
Y=-\frac13+\frac{xt}6-\frac x4\sum_{l\ge0}\omega_2(l)\,Q_lQ_{l+1},\qquad4\pi\,\delta\Ig_0=\frac13\Big(\frac x{1-x^2}-t\Big)+\frac{x^2}{1-x^2}\sum_{l\ge0}\omega_1(l)\,Q_lQ_{l+1},
\end{equation}
and with~\eqref{sm:c1c2int} they yield~\eqref{sm:c1c2}.

The angular integrals in $Y$ allow multipole degrees to differ by one or three, but the terms with a difference of three vanish. In $\delta\Ig_0$, the flux through the rod cancels the couplings between nonadjacent multipoles~\cite{Companion}.

\section*{S5. Analytic properties}

\emph{Reduction.} The recurrence and derivative relations for the $Q_l$ connect sums of $Q_lQ_{l+1}$ and of $Q_l^2$ with different weights, thereby reducing~\eqref{eq:Sdef} to
\begin{equation}\label{sm:Sreduced}
\Sc=-4\partial_t^2\Mm+\frac4x\partial_t\Mm-8\Mm+\frac{12}x-\frac{8t}{x^2}-\frac{32}3t+2t^2+2\,{\rm Li}_2\Big(\frac{2x}{1+x}\Big)+\frac{8}{\sqrt{1-x^2}}\,\chi_2(w),\qquad\partial_t=(1-x^2)\partial_x,
\end{equation}
with $w=\tanh(t/2)$ and $\chi_2(w)=\sum_{j\ge0}w^{2j+1}/(2j+1)^2$. For $\Mm_-=\sum_lQ_l^2/(2l+1)$ the same relations yield the equation
\begin{equation}\label{sm:hypeq}
\big[(1-x^2)(x\partial_t-1)^3+x^2(x\partial_t)^3\big]\Mm_-=x^2
\end{equation}
and $\Mm=(1-x\partial_t)\Mm_-/x$. The operator $x\partial_t$ multiplies $(x^2/(1-x^2))^n$ by $2n$, so the coefficients of the power series of $\Mm_-$ in $x^2/(1-x^2)$ obey a two-term recurrence, $\Mm_-=\sum_{n\ge0}(-1)^n[(2n)!!/(2n+1)!!]^3\,(x^2/(1-x^2))^{n+1}$, and~\eqref{eq:Z} follows. We analytically continue the hypergeometric functions along the negative real axis for $1/2<x^2<1$. The function $\Mm=-x-\frac19x^3+\frac{13}{675}x^5+\dots$ itself obeys
\begin{equation}\label{sm:Mode}
x^2(1-x^2)^2\Mm'''+x(1-x^2)(1-7x^2)\Mm''+(8x^4-3x^2-1)\Mm'+x\Mm=\frac1{1-x^2}.
\end{equation}

\emph{Elliptic solutions.} The homogeneous solutions are products of Legendre functions of half-integer degree, which are elliptic integrals and enter through the weight $1/(2l+1)$ in~\eqref{eq:Sdef} and in $\Mm_-$. This weight has a pole at $l=-\frac12$. Equation~\eqref{sm:hypeq} without its source is solved by $Q_{-1/2}(1/x)^2=4w\,\mathbf K(w)^2$, with the complete elliptic integral $\mathbf K(w)$ of the first kind; this solution equals $\frac{\pi^2}2\frac{x}{\sqrt{1-x^2}}\,{}_3F_2\big(\frac12,\frac12,\frac12;1,1;-\frac{x^2}{1-x^2}\big)$ by Clausen's formula and a quadratic transformation~\cite{Companion}. With the integral of the second kind $\mathbf E(w)$ and the integrals $\mathbf K'(w)=\mathbf K(\sqrt{1-w^2})$, $\mathbf E'(w)=\mathbf E(\sqrt{1-w^2})$ of the complementary modulus, three independent solutions of equation~\eqref{sm:Mode} without its source are
\begin{equation}\label{sm:y}
y_1=4\mathbf K(w)\big[\mathbf K(w)-\mathbf E(w)\big],\qquad y_2=\frac4{\pi^2}\mathbf K'(w)\,\mathbf E'(w),\qquad y_3=\frac8\pi\mathbf K(w)\,\mathbf E'(w)-2,
\end{equation}
and variation of constants yields
\begin{equation}\label{sm:Green}
\Mm=\tfrac12y_1(t)\!\int_0^t\!y_2(s)\,\dd s+\tfrac12y_2(t)\!\int_0^t\!y_1(s)\,\dd s-\tfrac14y_3(t)\!\int_0^t\!y_3(s)\,\dd s,
\end{equation}
where $w=\tanh(s/2)$ in the integrands.

\emph{Denominators.} For $k<2p$ a prime $p\ge5$ can enter the denominator of $c_k$ through $t$, the weights in~\eqref{eq:Sdef} and the series $Q_l=\sum_{i\ge0}\frac{(l+2i)!}{(2i)!!\,(2l+2i+1)!!}\,x^{l+1+2i}$.
For $p\ge7$ and $l=(p-1)/2+u$ with $u=-2,-1,0,1$, the coefficients of $pQ_l$ below order $x^{2p}$ reduce modulo $p$ to those of normalized Legendre functions of half-integer degree, up to a sign and a power of $x$~\cite{Companion}.
Equation~\eqref{eq:digits} and the single factor of $p$ in $k!$ for $p\le k<2p$ imply that the first denominator of $\Gb_{k,3}$ divisible by $p$ occurs at $k=p+4$ unless $p$ divides $56$.
Thus $7$ is absent from $\Gb_{11,3}$ and first occurs in $\Gb_{13,3}$, whose denominator is $245=5\cdot7^2$.
For even $j$ with $6\le j<p$, $p^3c_{p+j}$ is, modulo $p$, the coefficient of $x^j$ in
\begin{equation}\label{eq:Rell}
-\frac{128}{\pi^2}\frac{x^4}{(1-x^2)^3}\big[\bK(w)-\bE(w)\big]\Big[\bK(w)+\frac{1+w^2}{2w^2}\big(\bK(w)-\bE(w)\big)\Big]=-5x^6-\frac{297}{16}x^8-\frac{44559}{1024}x^{10}-\dots
\end{equation}
We have checked~\eqref{eq:Rell} against the coefficients of $f_3$ from~\eqref{eq:f3} for all 208 pairs $(p,j)$ with $7\le p\le61$ and $p+j\le121$. For a polylogarithm of an algebraic argument we would expect an algebraic function or a polylogarithm of lower weight rather than the elliptic integrals in~\eqref{eq:Rell}.

\emph{Horizon limit.} Near the horizon radius, $\alpha\to1$, the functions at $\lambda=1$ behave as
\begin{equation}\label{sm:near}
1+\Phi_0\simeq\Big(\frac{1-\alpha}2\Big)^{1/2},\qquad\Phi_1\simeq\frac{\frac43t-3}{16(1-\alpha)},\qquad\Phi_2\simeq-\frac{\frac{16}3t^2-\frac{56}3t+15}{96\cdot2^{3/2}\,(1-\alpha)^{5/2}},\qquad t\simeq\frac12\ln\frac2{1-\alpha}.
\end{equation}
At $\lambda=0$, the constants $1$ and $3$ replace the numerators $\frac43t-3$ and the quadratic in $t$, respectively.

\section*{S6. Predictions and verification}

\emph{Direct calculation.} We expand the linear response to $J_2$ in multipoles about body~1 and integrate the cubic energy over spheres modulo large primes (Appendix~C in~\cite{Companion}). We infer linear relations between partial sums using some terms and verify them against the remaining terms. These relations remain unproved. The calculation at $\lambda=1$ determines the local correction $\Delta_2=16/3$ at body~2 exactly for odd $k\le11$ and to at least 16 digits for $13\le k\le27$. From $k=13$ onward we use its exact value from a second calculation.

\emph{Recorded predictions.} All 13 coefficients for odd $3\le k\le27$ agree with~\eqref{eq:f3}. With $c_1=2$ held fixed, fitting $f_3^{(1)}$ to elementary terms and a sum of the form~\eqref{eq:Sdef} gave 13 equations of rank 10 and hence three consistency conditions. We recorded predictions for all odd $k\le121$ on 4 November 2026, before any $c_k$ beyond $k=27$ was known. The subsequent derivation reproduced the fitted function.

\emph{Residues.} For $k=29,31,\dots,51$ all 60 residues modulo five primes near $2^{62}$ agree with the predictions. The denominator and size bounds of Appendix~C in~\cite{Companion} are needed only for rational reconstruction.

\emph{Other values of $\lambda$.} We recover $c_k(0)=k+1$ and the coefficient of $\lambda^2$ modulo two primes for odd $k\le27$. The third finite difference at $\lambda=-1,0,1,2$ vanishes modulo one prime. These tests all use the same field at $\lambda=1$.

\emph{Momentum space.} We compute the coefficients $\beta_1,\beta_2$ of $\lambda-1$ and $(\lambda-1)^2$ for $\Gb_{3,3}$ and $\Gb_{5,3}$ by momentum-space integrals. By the degree bound in S2, the coefficients of $\lambda$ and $\lambda^2$ are $\beta_1-2\beta_2$ and $\beta_2$. Together with the published values at $\lambda=1$, they reproduce both polynomials in the main text.

\emph{Coefficients.} Table~\ref{tab:cK} lists the first $c_k$ and their parts, and Appendix~B in~\cite{Companion} gives $c_k$ through $k=51$ and the coefficients of $\Phi_2$ through $\alpha^{22}$.

\begin{table}[!hb]
\caption{\label{tab:cK}The coefficients $c_k=\Gb_{k,3}/k!$ and their parts in \eqref{eq:lambda} at $\lambda=1$, where $[x^k]$ denotes the coefficient of $x^k$. Only odd $k$ occur.}
\begin{ruledtabular}
\footnotesize
\begin{tabular}{rrrrrr}
$k$ & $k+1$ & $[x^k]f_3^{(1)}$ & $[x^k]f_3^{(2)}$ & $c_k$ & $\Gb_{k,3}$\\
\hline
1 & $2$ & $0$ & $0$ & $2$ & $2$\\
3 & $4$ & $0$ & $80$ & $84$ & $504$\\
5 & $6$ & $8/3$ & $256$ & $794/3$ & $31760$\\
7 & $8$ & $128/15$ & $8128/15$ & $2792/5$ & $2814336$\\
9 & $10$ & $83984/4725$ & $895744/945$ & $4609954/4725$ & $1770222336/5$\\
11 & $12$ & $26624/875$ & $35005072/23625$ & $7201484/4725$ & $60838136832$\\
13 & $14$ & $2958147224/63669375$ & $410485699648/191008125$ & $84406851014/38201625$ & $3370872002095104/245$\\
15 & $16$ & $16176398002432/245827456875$ & $18620908654592/6303268125$ & $149265014968304/49165491375$ & $305694750655086592/77$\\
\end{tabular}
\end{ruledtabular}
\end{table}

\end{document}